\documentclass[journal]{new-aiaa}
\usepackage[utf8]{inputenc}
\usepackage{textcomp}
\usepackage{graphicx}
\usepackage{amsmath}
\usepackage{siunitx}
\usepackage{longtable,tabularx}
\usepackage{booktabs}
\newcommand{\doublerule}[2]{\specialrule{\lightrulewidth}{#1}{1.5pt}\specialrule{\lightrulewidth}{0pt}{#2}}
\renewcommand{\toprule}{\doublerule{0pt}{\belowrulesep}}
\renewcommand{\bottomrule}{\doublerule{\aboverulesep}{0pt}}
\usepackage{needspace}

\makeatletter
\renewcommand{\maketitle}{\begingroup
  \renewcommand\and{\\[0.6\baselineskip]}\centering\singlespacing
  {\LARGE\bfseries\@title\par}\vskip1.6\baselineskip
  \@author\par\endgroup
  \vskip\baselineskip\thispagestyle{empty}\setcounter{footnote}{0}}
\makeatother
\title{Robustifying Neural Policies for Planetary Landing through Population-Based Adversarial Reinforcement Learning}

\author{Miguel Leiva-V\'elez\footnote{PhD Candidate in Aerospace Engineering, ETSI Aeron\'autica y del Espacio, Universidad Polit\'ecnica de Madrid, Plaza del Cardenal Cisneros~3, 28040 Madrid, Spain. Corresponding author, miguel.leiva.velez@alumnos.upm.es.}}
\affil{Universidad Polit\'ecnica de Madrid, Madrid, Spain}
\author{Andrea Scorsoglio\footnote{R\&D Software Engineer, Space4 Center, 750 N. Cherry Ave., Tucson, AZ 85719, USA.}}
\affil{University of Arizona, Tucson, Arizona, USA}
\author{Nicolas Gaston Rozado\footnote{Senior Researcher, Indra Sistemas S.A., Avenida de Bruselas 35, 28108 Alcobendas, Madrid, Spain.}}
\affil{Indra Sistemas S.A., Alcobendas, Madrid, Spain}
\author{Hodei Urrutxua\footnote{Associate Professor, Escuela de Ingenier\'ia de Fuenlabrada, Universidad Rey Juan Carlos, Camino del Molino 5, 28942 Fuenlabrada, Spain.}}
\affil{Universidad Rey Juan Carlos, Fuenlabrada, Spain}
\author{V\'ictor Rodr\'iguez-Fern\'andez\footnote{Associate Professor of Computer Science, Department of Computer Systems Engineering, Universidad Polit\'ecnica de Madrid, Calle \mbox{Alan Turing} s/n, 28031 Madrid, Spain.}}
\affil{Universidad Polit\'ecnica de Madrid, Madrid, Spain}
\author{Roberto Furfaro\footnote{Full Professor, Department of Systems and Industrial Engineering and Department of Aerospace and Mechanical Engineering, University of Arizona, 1127 E. James E. Rogers Way, Tucson, AZ 85721, USA.}}
\affil{University of Arizona, Tucson, Arizona, USA}

\begin{document}

\maketitle

\begin{abstract}
While deep reinforcement learning has shown considerable promise for propulsive planetary landing, most approaches still rely on domain randomization to improve the robustness of the resulting controllers. However, random sampling alone can miss coordinated perturbations that exploit policy vulnerabilities and cause landing failure. Finding such perturbations is itself a high-dimensional sequential decision problem, as their effect depends on when they act and how the landing policy reacts. This work proposes a league in which the landing policy of a six-degree-of-freedom lander with a gimbaled main engine and sixteen thrusters competes in an asymmetric zero-sum game against a growing population of perturbation agents, which learn to apply diverse, physically bounded, state-dependent external loads and actuator faults. Round after round, the league moves from exposing general weak points to less common ones that are harder to find, iteratively hardening the policy while it retains its nominal landing accuracy. By continually adapting the search for vulnerabilities to the evolving landing policy, the league pushes the robustness of learned landing controllers well beyond what domain randomization alone achieves.
\end{abstract}

\clearpage
\section*{Nomenclature}

{\renewcommand\arraystretch{1.0}\renewcommand\theHtable{nomenclature.\arabic{table}}
\noindent\begin{longtable*}{@{}l @{\quad=\quad} l@{}}
$\mathbf{a}$ & policy action \\
$\mathcal{A}$ & adversary population \\
$\mathbf{F}_d$, $\boldsymbol{\tau}_d$ & disturbance force, N, and body torque, N$\cdot$m \\
$g$ & lunar gravitational acceleration, m/s$^2$ \\
$I_{sp}$ & specific impulse, s \\
$\mathbf{J}$ & inertia matrix, kg$\cdot$m$^2$ \\
$m$ & vehicle mass, kg \\
$n_\text{out}(s)$ & maximum number of thruster outages at severity $s$ \\
$\mathbf{q}$ & attitude quaternion \\
$\mathbf{r}$, $\mathbf{v}$ & position and velocity relative to the pad, m and m/s \\
$s$ & disturbance severity \\
$s_j$ & severity level $j$, $s_j = j/16$, from $s_0 = 0$ to $s_8 = 0.5$ \\
$T_\text{max}$ & maximum main-engine thrust, N \\
$\mathbf{v}_\text{ref}$ & reference velocity field, m/s \\
$\alpha$ & adversary policy \\
$\delta$ & engine misalignment angle, deg \\
$\eta$ & main-engine efficiency, $1-\ell$ \\
$\theta$ & tilt from the local vertical, deg \\
$\ell$ & fractional main-engine thrust loss \\
$\pi_0$, $\pi_S$ & nominal and stochastically trained landing policies \\
$\pi_L$ & league landing policy \\
$\boldsymbol{\omega}$ & body angular rate, rad/s
\end{longtable*}}
\setcounter{table}{0}

\section{Introduction}

\lettrine{P}{ropulsive} planetary landing has long been essential to reaching the surface of worlds with no atmosphere or one too thin to provide sufficient aerodynamic braking, as well as to landing vehicles that cannot rely on aerodynamic deceleration. Despite decades of development and its central role in planetary exploration, it remains a major technical challenge for space agencies and companies. Retropropulsive descent requires precise guidance, navigation and control (GNC) of nonlinear, coupled dynamics while satisfying simultaneous constraints on approach geometry, vehicle stability, propellant consumption, flight time and touchdown accuracy. The controller must anticipate the consequences of its actions over the entire descent while responding to disturbances within fractions of a second. This combination of long-horizon planning, precise execution and rapid response makes propulsive landing a demanding testbed for robust control methods.

Powered-descent guidance has evolved with the computers that flew it. In its braking and approach phases, Apollo flew polynomial guidance, a closed-form law that steers toward targets chosen on the ground, computing the acceleration command from the current state and the time to go without optimizing propellant on board~\cite{klumpp1974apollo,song2020survey}. Such explicit laws are cheap and inherently closed-loop. Zero-effort-miss/zero-effort-velocity (ZEM/ZEV) guidance is another law of this kind~\cite{guo2013zemzev}, and Apollo guidance generalizes into a tunable family~\cite{lu2019augmented}. In their basic form, however, these laws only aim at the terminal state, so minimizing propellant or respecting thrust bounds along the descent takes additional design~\cite{guo2013zemzev,lu2019augmented}. Lossless convexification removed those limits for a point-mass model of the vehicle. Under stated conditions, relaxing the nonconvex thrust bounds leaves the minimum-fuel solution unchanged, so the discretized problem with its glide-slope constraint can be posed as a second-order cone program that solvers reliably solve to global optimality~\cite{acikmese2007convex,acikmese2013lossless}. When the target is out of reach, the same approach lands as close to it as the propellant allows~\cite{blackmore2010minimum}. Flight tests on a rocket-powered testbed first flew trajectories computed on the ground~\cite{acikmese2013gfoldflight} and then trajectories computed on board~\cite{scharf2017implementation}, and convex optimization now lands reusable boosters~\cite{blackmore2016autonomous}. Point-mass planners leave the attitude to a faster inner loop~\cite{malyuta2022convex}, whereas successive convexification plans translation and attitude together, in under a second in simulation but without the guarantees of lossless convexification~\cite{szmuk2020successive}.

Optimization-based guidance either tracks the planned trajectory with feedback or re-solves it from the current state as model predictive control~\cite{malyuta2021advances}, and each solution is only as good as its model~\cite{song2020survey}. The six-degree-of-freedom problem solved by successive convexification assumes still air and limits the angle of attack at high speed, where the aerodynamic loads are uncertain~\cite{szmuk2020successive}, minimum-fuel profiles often ride a throttle limit and leave no authority to correct in that direction unless a margin is reserved~\cite{ridderhof2021minimum}, and a hardware failure may force the vehicle to replan more than once in a descent~\cite{blackmore2016autonomous}. Robustness to what the model omits therefore remains an open front of powered-descent guidance~\cite{malyuta2021advances}. Classical control has long addressed this need with designs whose guarantees hold for a specified class of uncertainty, disturbances or faults, such as $H_\infty$ and $\mu$-synthesis~\cite{zhou1996robust}, sliding-mode~\cite{shtessel2014sliding}, adaptive~\cite{lavretsky2013robust} and tube-based predictive control~\cite{mayne2005tube} and fault-tolerant control~\cite{zhang2008ftc}, some of them applied to powered descent~\cite{wibben2016sliding}, but each guarantee rests on a model of known structure.

Deep reinforcement learning (DRL) complements these methods by moving the computational burden of optimization from flight to training. Neural networks learn rich representations of high-dimensional data, while reinforcement learning explores complex state-action spaces and optimizes sequences of decisions for their cumulative long-term outcome. Together, these capabilities yield policies that can integrate guidance, navigation and control in a single network and handle many actuators, complex disturbances, coupled dynamics and high-dimensional sensor inputs. After its first large-scale demonstrations in games, from Atari~\cite{mnih2015dqn} and Go~\cite{silver2016alphago} to StarCraft~II~\cite{vinyals2019alphastar}, DRL has succeeded in robotics, where legged robots traverse complex terrain not encountered during training~\cite{lee2020quadrupedal,miki2022perceptive}, and in aerial vehicles, where quadrotor policies have defeated human champions in racing~\cite{kaufmann2023champion}, outperformed optimal control at the performance limits of the vehicle~\cite{song2023reaching} and maintained hover inside a narrow pipe despite self-induced turbulent airflow~\cite{bauersfeld2026pipe}.

In propulsive landing~\cite{izzo2019survey}, networks trained on optimal trajectories run in real time and produce near-optimal landings in simulation~\cite{sanchez2018realtime}, and DRL has been used to learn fuel-efficient pinpoint landing~\cite{gaudet2014adaptive}, adapt the gains of ZEM/ZEV guidance~\cite{furfaro2020zemzev}, map the state of a six-degree-of-freedom lander directly to individual engine thrust commands~\cite{gaudet2020sixdof}, integrate guidance with navigation, image-based sensing and safe-site selection~\cite{gaudet2020adaptive,scorsoglio2022image,scorsoglio2025meta}, outperform a feedforward baseline in nominal and off-nominal pinpoint landing through recurrent meta-learning~\cite{federici2024meta}, and shape the cost function of a model predictive controller~\cite{federici2026rlempc}. Despite the stringent robustness requirements of landing, these works rely on domain randomization~\cite{tobin2017domain} to generalize to unseen conditions. Random sampling, however, estimates average behavior and says little about rare, coordinated disturbance histories, which in a space of tens to thousands of dimensions per time step may never be drawn.

The guarantees of robust control do not carry over to such policies, since a neural network is not a model of known structure and formally verifying one remains limited to small networks and short horizons~\cite{liu2021verify}. A natural remedy is to search for the conditions under which a policy fails and train on them. Such a search is difficult for two reasons: the space of disturbance histories is vast, and the policy is a closed-loop feedback law whose response depends on tens to hundreds of thousands of parameters and, in recurrent architectures, on its internal memory. Safety validation has long searched for failures instead of sampling them~\cite{corso2021survey,lee2020ast}, and adversarial search finds failures of learned agents that Monte Carlo evaluation misses entirely~\cite{uesato2019rigorous}. Finding the most damaging disturbance history over a descent is itself a sequential decision problem in a high-dimensional space with coupled dynamics, which is the same kind of problem DRL solves for the controller. The capabilities that let a policy learn to land can therefore train a second agent, the adversary, to learn when and how that policy fails. Robust adversarial reinforcement learning (RARL) builds on this idea: the adversary learns in a zero-sum game to apply the disturbances that degrade the controller most, and the controller trains against it~\cite{morimoto2005robust,pinto2017rarl}. Since the adversary observes the state and acts at every step, it searches over entire disturbance histories and adapts them to the policy's reactions, which is what finding the worst case over a descent requires.

Our earlier work took a first step~\cite{leivavelez2026adversarial}. With three-degree-of-freedom dynamics, a learned adversary found weak spots in a DRL landing controller and a first campaign hardened it, with two lessons. Simplified dynamics omit most of the actuators, and so most of the ways the vehicle can fail. And training against a single adversary made the controller overspecialize to it, a known weakness of RARL along with the instability of alternating between the two agents~\cite{zhang2020stability} and adversaries strong enough to make the task unsolvable~\cite{dennis2020paired}. On robotic benchmarks, a policy trained against one adversary is exploited by new ones, and one trained against a population of adversaries is more robust~\cite{vinitsky2020populations}. Game-playing agents solved the same problem with populations. Self-play can chase strategic cycles and forget earlier opponents~\cite{balduzzi2019openended}, so AlphaStar trained its agents in a league of past and present agents and dedicated exploiters~\cite{vinyals2019alphastar}, building on fictitious self-play and policy-space response oracles~\cite{heinrich2015fsp,lanctot2017psro}. Those leagues are symmetric, every agent plays the same game and the agents supply their own curriculum through self-play~\cite{silver2018alphazero,bansal2018emergent}, whereas landing policy and adversary have different observations, actions and objectives, so the adversaries form a separate population that the lineage of landing policies cannot replace, and the methods that suppress cycling and forgetting were developed mainly for symmetric games~\cite{czarnecki2020spinning,liu2024neupljpsro}.

This paper brings league training to propulsive landing. A six-degree-of-freedom lander with a gimbaled main engine and sixteen thrusters is hardened in an asymmetric league against a growing population of adversaries that command external loads and actuator faults. The contributions are as follows:
\begin{enumerate}
\item A six-degree-of-freedom landing problem with a physically bounded disturbance envelope scaled by a single severity, in which an exact torque-authority test keeps the vehicle controllable under every admissible combination of thruster outages.
\item Evidence that domain randomization is insufficient. A landing policy that withstands structured random disturbances almost without failure loses most of its landings when a learned adversary informedly selects the disturbances within the same envelope.
\item An asymmetric league in which a growing population of learned adversaries attacks the landing policy, which in turn trains against the whole population. The league exposes and closes a new weakness in every round while preserving the nominal landing performance.
\item A high-throughput simulation environment written in C and coupled with PufferLib~\cite{suarez2026puffer4,pufferlibrepo}, which makes large-scale adversarial training and evaluation tractable on a single GPU.
\end{enumerate}
Section~\ref{sec:problem} describes the vehicle, the task and the disturbance envelope, Section~\ref{sec:method} the policies, the training pipeline and the evaluation protocol, Section~\ref{sec:results} the results, and Section~\ref{sec:conclusions} discusses them and concludes.

\section{Landing Problem}\label{sec:problem}

\subsection{Vehicle and Dynamics}

This study works like a robotics laboratory, which validates a method on a well-characterized vehicle in a simulated testing ground. The vehicle is the Apollo Lunar Module, a proven, fully dimensioned and optimized lander, documented in detail~\cite{orloff2000apollo} and used in earlier DRL landing studies~\cite{scorsoglio2022image,federici2026rlempc}. The simulation keeps its mass, thrust, specific impulse and lunar gravity, and the testing ground goes beyond the lunar environment. It adds disturbances of other landing environments, such as the forces and torques of winds and atmospheres, together with propulsion faults and thruster failures (Sec.~\ref{sec:envelope}), so that the test covers a richer set of conditions than the Moon alone would pose. The question is whether a training method improves the robustness of a learned controller to rich, physically bounded disturbances on a well-known vehicle, not how the Lunar Module would fare on the Moon.

\begin{figure}[!htb]
\centering
\includegraphics[width=\textwidth]{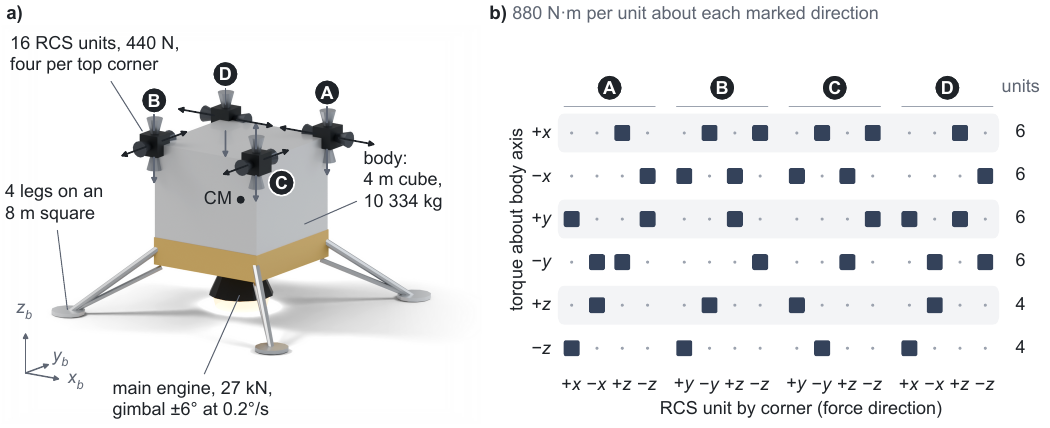}
\caption{Lander geometry: a) RCS units on the top corners A-D, gimbaled main engine and legs, b) units that produce torque about each body axis.}
\label{fig:vehicle}
\end{figure}

The simulated vehicle is a rigid cube of side \SI{4}{m} and initial mass \SI{10334}{kg} (Fig.~\ref{fig:vehicle}, Table~\ref{tab:vehicle}). A throttleable main engine on the body $z$ axis sits on a gimbal with $\pm6^\circ$ travel and a slew rate of $0.2^\circ$/s. Sixteen on-off reaction-control system (RCS) thrusters of \SI{440}{N} are grouped four to a top corner, a lateral pair and a vertical pair each, and four legs end in feet on an \SI{8}{m} square. A unit is named by its corner and the direction of its force, so that A$-x$ pushes along $-x$ from corner A, and the arrows of Fig.~\ref{fig:vehicle}a show that force. Each unit produces \SI{880}{N\cdot m} about each of the two body axes it serves (Fig.~\ref{fig:vehicle}b).

\begin{table}[!htb]
\caption{Vehicle, environment and task parameters}
\label{tab:vehicle}
\centering
\small
\begin{tabular}{@{}lll@{}}
\toprule
Parameter & Value & Unit \\ \midrule
Initial mass $m_0$ & 10\,334 & kg \\
Maximum main thrust $T_\text{max}$ & 27\,000 & N \\
Specific impulse $I_{sp}$ & 311 & s \\
Lunar gravity $g$ & 1.625 & m/s$^2$ \\
Body (cube side) & 4 & m \\
Inertia $J_{xx}=J_{yy}=J_{zz}$ (fixed) & 27\,557 & kg$\cdot$m$^2$ \\
Gimbal range, rate & $\pm6$, 0.2 & deg, deg/s \\
RCS thrusters & 16 $\times$ 440 & N \\
Legs: length, foot square & 1.5, 8 & m \\
Contact stiffness & $5\times10^4$ & N/m \\
Contact damping, friction & $1.8\times10^4$, 0.7 & N$\cdot$s/m, - \\
Time step, episode limit & 0.1, 120 & s \\
Spawn altitude & $\mathcal{U}[50, 1000]$ & m \\
Spawn horizontal offset & within $0.15\,\times$ altitude & m \\
Spawn velocity & $\mathbf{v}_\text{ref}$ (Sec.~\ref{sec:reward}), 10\% transverse perturbation & m/s \\
Spawn tilt (any heading), body rate & $\le 15$, $\le 0.1$ & deg, rad/s \\
Touchdown speed, body rate, tilt & $<1.5$, $<0.4$, $<20$ & m/s, rad/s, deg \\
Touchdown distance from the pad center & $\le 15$ & m \\ \bottomrule
\end{tabular}
\end{table}

Translational and rotational motion follow
\begin{align}
m\,\dot{\mathbf{v}} &= \mathbf{R}(\mathbf{q})\left[\mathbf{F}_\text{main} + \mathbf{F}_\text{rcs}\right] + \mathbf{F}_d + \mathbf{F}_c + m\,\mathbf{g} \label{eq:trans}\\
\mathbf{J}\dot{\boldsymbol{\omega}} + \boldsymbol{\omega}\times\mathbf{J}\boldsymbol{\omega} &= \boldsymbol{\tau}_\text{rcs} + \boldsymbol{\tau}_d + \boldsymbol{\tau}_c \label{eq:rot}\\
\dot{m} &= -\frac{T + \sum_i u_i T_\text{rcs}}{I_{sp}\,g_0} \label{eq:mass}
\end{align}
where $\mathbf{R}(\mathbf{q})$ rotates body to world axes, $u_i\in\{0,1\}$ are the RCS valve states, $\mathbf{F}_d$ and $\boldsymbol{\tau}_d$ are the disturbance force and torque, and $\mathbf{F}_c$, $\boldsymbol{\tau}_c$ come from a spring-damper-friction model at each foot. The model assumes that the main thrust always passes through the center of mass, so the gimbal only tilts the thrust direction, the engine produces no torque and attitude depends on the RCS alone. The delivered thrust $\mathbf{F}_\text{main}$ points along the gimbal deflection plus any disturbance misalignment $\delta$, and its magnitude is $\eta\,T$ for the commanded thrust $T$, with $\eta = 1-\ell$ the engine efficiency, so a thrust loss costs force but not propellant. The equations are integrated with a fourth-order Runge-Kutta scheme at \SI{0.1}{s}, the control period, with the commands held over the step, a choice discussed in Sec.~\ref{sec:compute}.

\subsection{Task and Success Criteria}

\begin{figure}[!htb]
\centering
\includegraphics[width=\textwidth]{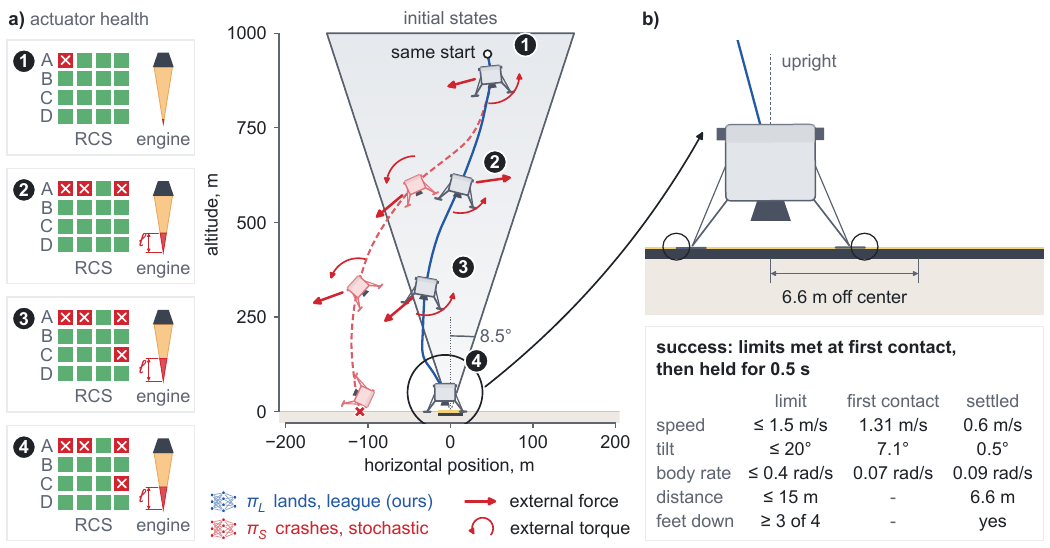}
\caption{Landing task: a) two approaches from the same initial state against an adversary, b) one touchdown of $\pi_L$ at $s_8$ against the success limits.}
\label{fig:task}
\end{figure}

The study covers the most demanding part of the powered descent, the last kilometer above the pad, where the vehicle is close to the ground, an error leaves the least time to correct it and the touchdown limits must be met. The landing policy commands the main engine, its gimbal and the sixteen thrusters, and must take the vehicle from an approach cone above the pad to a safe, pinpoint touchdown (Fig.~\ref{fig:task}) in spite of failed thrusters, lost or misaligned engine thrust and external loads. These perturbations follow either a stochastic law or an informed perturbation vector chosen by an adversary (Sec.~\ref{sec:envelope}). Figure~\ref{fig:task}a sketches two such approaches, with the external loads and the failed actuators in red. The league policy $\pi_L$ lands, and the cards 1 to 4 show its RCS units and its thrust loss $\ell$ along the descent, whereas $\pi_S$ crashes.

Episodes start anywhere inside the cone, with the initial states of Table~\ref{tab:vehicle}. An episode that starts lower stands for the rest of an approach from the top, so a disturbance can strike at any point of the descent. The initial state is the one thing that is random in every episode of every policy, in training and in evaluation, whatever the source of the perturbations. An episode succeeds when the vehicle rests on at least three feet within the touchdown limits of Table~\ref{tab:vehicle} for five consecutive steps. The first ground contact must meet the speed, rate and tilt limits, or the episode ends as a failure, and a body corner touching the ground is a crash. Propellant is penalized but never dominates, as the vehicle carries enough for every landing.

\subsection{Disturbance Envelope}\label{sec:envelope}

The disturbances are part of the testbed. Their channels, ranges and laws are experimental choices of this study, simple mathematical descriptions of how real loads and faults could act on a lander, set to degrade a well-trained landing policy significantly while keeping the task feasible. They are not derived from the environment of the Lunar Module or of any particular mission, which only mission data and domain knowledge could provide, and a mission would replace them with models of its own while the training method stays the same. Three requirements shaped them:
\begin{enumerate}
\item Every disturbance must be physical, bounded in size and in how fast it can change, so that whatever an adversary learns could happen to a real vehicle.
\item Random and learned disturbances must be directly comparable, so both act through the same channels, bounds and filters.
\item A single number, the severity, must set the strength of every channel, so that results at different strengths can be compared.
\end{enumerate}

\begin{figure}[!htb]
\centering
\includegraphics[width=\textwidth]{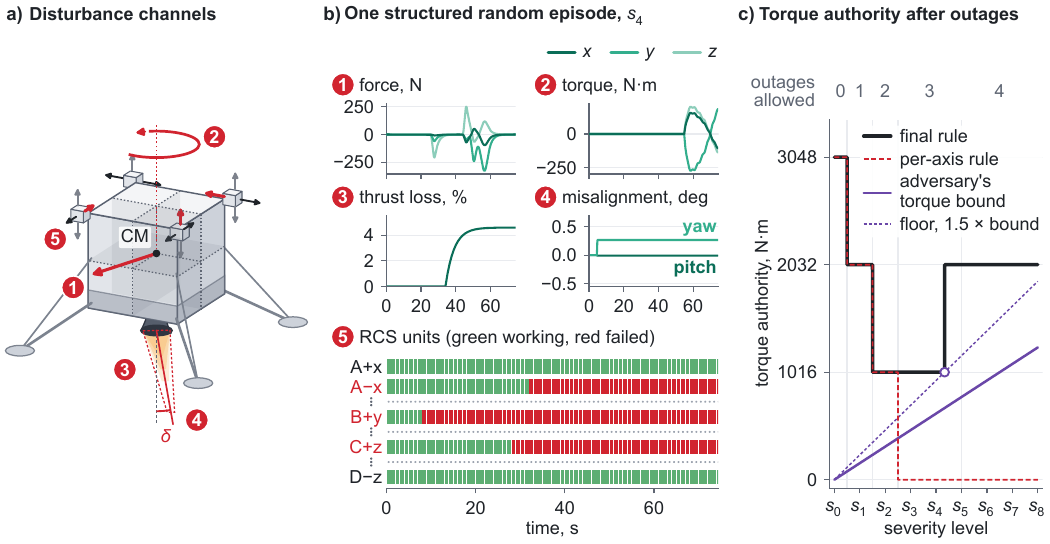}
\caption{Disturbance envelope of the landing task.}
\label{fig:disturbance}
\end{figure}

\paragraph{Channels.} Five channels act on the vehicle (Fig.~\ref{fig:disturbance}a, Table~\ref{tab:levels}), numbered in the figure as (1) the external force at the center of mass (CM), (2) the body torque, (3) the thrust loss, (4) the thrust misalignment $\delta$ and (5) the RCS outages. Figure~\ref{fig:disturbance}b shows them in one structured random episode flown by $\pi_S$. At every step the source, random or learned, issues 25 commands in $[-1,1]$, and the simulator turns them into physical disturbances scaled by the severity $s$ of the episode. Each channel has the simplest dynamics that meet the first requirement, a bound on its size and a limit on how fast it can change:
\par\Needspace{3\baselineskip}
\begin{itemize}
\item \emph{External force and body torque}, which stand for loads such as winds, plume interaction or sloshing. With $\hat{\mathbf{u}}$ a command vector clipped to the unit ball, the force, in the pad frame, and the torque follow
\begin{align}
\mathbf{F}_{d,k+1} &= \lambda\,\mathbf{F}_{d,k} + (1-\lambda)\,s\,F_\text{max}\,\hat{\mathbf{u}}_{F,k} \label{eq:force}\\
\boldsymbol{\tau}_{d,k+1} &= \lambda\,\boldsymbol{\tau}_{d,k} + (1-\lambda)\,s\,\tau_\text{max}\,\hat{\mathbf{u}}_{\tau,k} \label{eq:torque}
\end{align}
with $F_\text{max} = \SI{2500}{N}$, $\tau_\text{max} = \SI{2500}{N\cdot m}$ and $\lambda = 0.95$. Clipping to the unit ball bounds the size of a load whatever its direction, so a source chooses the direction freely and the magnitude up to $s\,F_\text{max}$. The first-order filter is the simplest model of a load that cannot change instantly. Every step moves the load 5\% of the way toward its command, a time constant of about \SI{2}{s}. Without it, a learned source could reverse the whole force from one \SI{0.1}{s} step to the next, an attack that no wind or structural load could deliver.
\item \emph{Thrust loss}. The engine efficiency follows the same filter, $\eta_{k+1} = \lambda_T\eta_k + (1-\lambda_T)\left[1 - s\,\ell_\text{max}\max(0, u_{\ell,k})\right]$, with $\lambda_T = 0.98$ and $\ell_\text{max} = 0.2$. The failure modes and degradation laws of the engine are not modeled in this study, so we made a conservative choice and treated the loss as progressive, with a time constant of about \SI{5}{s} that is neither instantaneous nor too long.
\item \emph{Thrust misalignment}. The angle about each of the pitch and yaw axes moves toward its command at a limited rate, as a mechanical deflection does, $\delta_{k+1} = \delta_k + \mathrm{clip}(s\,\delta_\text{max}u_{\delta,k} - \delta_k, \pm\dot\delta_\text{max}\Delta t)$, with $\delta_\text{max} = 5^\circ$ and $\dot\delta_\text{max} = 1^\circ$/s.
\item \emph{RCS outages}. The remaining sixteen commands score the RCS units. Every two seconds, units scoring above 0.5 fail, strongest first, up to $n_\text{out}(s)$ units and subject to the authority rule below. A failed unit stays failed, like a valve stuck closed.
\end{itemize}
The bounds and time constants are experimental choices as well, and their size is best read against the vehicle. The time constants are a few seconds, long against the \SI{0.1}{s} control step, so that no source can switch a load from one step to the next, and short against a descent of up to two minutes, so that a source can still change its loads many times before touchdown. A much shorter constant would admit abrupt, unphysical attacks, and a much longer one would turn every load into a constant bias. At $s = 1$ the bounds are close to what the vehicle can oppose: the torque bound against \SI{3048}{N\cdot m} of intact torque authority, the misalignment against a gimbal travel of $6^\circ$, and a thrust loss that leaves \SI{21.6}{kN} of thrust for a lunar weight of \SI{16.8}{kN}. The levels used in this study stay in the lower half of that range. There each channel is small when taken alone, the force at the strongest level being 7\% of the lunar weight, and the difficulty lies in their combination (Sec.~\ref{sec:mechanism}).

\begin{table}[!htb]
\caption{Severity levels: bound of each channel, outages allowed and least torque authority left by the outage rule}
\label{tab:levels}
\centering
\small
\setlength{\tabcolsep}{5pt}
\begin{tabular}{@{}lccccccc@{}}
\toprule
Level & $s$ & $\|\mathbf{F}_d\|$, N & $\|\boldsymbol{\tau}_d\|$, N$\cdot$m & $\ell$, \% & $|\delta|$, deg & $n_\text{out}$ & Authority, N$\cdot$m \\ \midrule
$s_0$ & 0 & 0 & 0 & 0 & 0 & 0 & 3048 \\
$s_1$ & 0.0625 & 156 & 156 & 1.25 & 0.31 & 1 & 2032 \\
$s_2$ & 0.125 & 313 & 313 & 2.5 & 0.63 & 2 & 1016 \\
$s_3$ & 0.1875 & 469 & 469 & 3.75 & 0.94 & 3 & 1016 \\
$s_4$ & 0.25 & 625 & 625 & 5.0 & 1.25 & 3 & 1016 \\
$s_5$ & 0.3125 & 781 & 781 & 6.25 & 1.56 & 4 & 2032 \\
$s_6$ & 0.375 & 938 & 938 & 7.5 & 1.88 & 4 & 2032 \\
$s_7$ & 0.4375 & 1094 & 1094 & 8.75 & 2.19 & 4 & 2032 \\
$s_8$ & 0.5 & 1250 & 1250 & 10.0 & 2.50 & 4 & 2032 \\ \bottomrule
\end{tabular}
\end{table}

\paragraph{Severity.} How strong a disturbance a landing policy can survive was not known in advance. The severity $s\in[0,1]$ therefore scales the bound of every channel and the number of outages allowed, and the study proceeds by discrete levels, so that the strength at which each policy starts to fail can be read directly. Evaluations use nine levels (Table~\ref{tab:levels}), $s_0 = 0$ without disturbances and $s_j = j/16$ up to the strongest, $s_8 = 0.5$, which bounds the attack range and is the strongest level at which the outage rule (Sec.~\ref{sec:feasibility}) still admits four failed units. Each level is a physical budget, and the question throughout is which policies survive its worst use. Training draws $s$ continuously over $[0, s_8]$, stratified into eight equal sub-ranges: the thousands of parallel environments are split into eight equal groups, and each group draws from one sub-range. As we found in the experiments of our earlier three-degree-of-freedom study~\cite{leivavelez2026adversarial}, without the strata the adversaries drive every channel to its maximum and the landing policy forgets moderate disturbances.

\paragraph{Structured random laws.} The random laws are simple models of how physical disturbances evolve, written to be plausible and varied rather than fitted to a particular environment. Our initial studies drew a new random force at every time step. After the first results and some analysis this approach was discarded. It is not very realistic and, above all, it acts like an isotropic pressure field that the inertia of the vehicle averages out, so it barely moved the vehicle even at the largest bound. Physical disturbances are instead correlated in time, as a crosswind or a stuck valve is, and the random source therefore draws, in each episode, a temporally correlated law for each channel group. Each of the five groups is active with probability 0.7, and at least one always is. This probability sets how many disturbances act together, and with it how hard a random episode is. We set it by hand, like the ranges of the laws below, so that most episodes combine several disturbances, three or four groups on average, while 3\% of them still isolate a single group and 17\% apply all five, and stochastic training meets all of these cases. A lower value would test mostly one group at a time, and a value of one would leave no episode with an intact engine or a full set of thrusters. As Sec.~\ref{sec:nominal} shows, the value matters for a policy that has never met disturbances and hardly for one trained against them.

The laws set the direction and the magnitude of a load separately, so that persistent, intermittent and oscillating loads of any strength within the bound can be drawn. Force and torque each follow one of three laws, chosen with equal probability:
\begin{itemize}
\item \emph{Drift}, a persistent load whose direction wanders, like a crosswind. The direction $\mathbf{d}$ random-walks on the unit sphere, $\mathbf{d}_{k+1} \propto \mathbf{d}_k + (\mathbf{I} - \mathbf{d}_k\mathbf{d}_k^\top)\,\omega_d\sqrt{\Delta t}\,\boldsymbol{\xi}_k$, where the projection keeps each step tangent to the sphere, and the magnitude relaxes to a random mean with correlation time $\tau_m$, $m_{k+1} = \mu + \rho\,(m_k - \mu) + 0.15\sqrt{1-\rho^2}\,\varepsilon_k$, with $\rho = e^{-\Delta t/\tau_m}$, turn rate $\omega_d\sim\mathcal{U}[0, 15]$~deg/$\sqrt{\text{s}}$, $\mu\sim\mathcal{U}[0.4, 1]$, $\tau_m\sim\mathcal{U}[5, 30]$~s, and standard normal $\boldsymbol{\xi}_k$, $\varepsilon_k$.
\item \emph{Gust}, intermittent pulses with the one-minus-cosine shape of the discrete gusts used for aircraft loads~\cite{hoblit1988gust}, $A\,\tfrac12\left[1-\cos(2\pi t'/T_g)\right]$, in random directions and separated by exponential waits whose mean is drawn from $\mathcal{U}[8, 30]$~s, with $T_g\sim\mathcal{U}[2, 10]$~s and $A\sim\mathcal{U}[0.5, 1]$.
\item \emph{Sine}, an oscillating load along a fixed random axis, one to three sinusoids with total amplitude $\mathcal{U}[0.5, 1]$, periods log-uniform in $[2, 50]$~s and random phases.
\end{itemize}
With probability 0.3, the law switches on only below a random altitude in $\mathcal{U}[20, 300]$~m. The thrust-loss command is a step, with probability 0.5, or a ramp of $\mathcal{U}[2, 20]$~s to a level in $\mathcal{U}[0.3, 1]$, starting at a time in $\mathcal{U}[0, 40]$~s. The misalignment command is a constant pair in $\mathcal{U}[-1, 1]^2$ applied from a time in $\mathcal{U}[0, 40]$~s, and one to four random units fail at times in $\mathcal{U}[0, 60]$~s. These commands pass through the same channel dynamics as the adversary's, so random and learned disturbances are directly comparable.

Each structured law gives its group one shape per episode, and the thrust loss, the misalignment and the outages stay fixed once they set in, so the laws never produce, for example, a misalignment that changes during the descent or a thrust loss that recovers. Stochastic training should also meet such histories. A quarter of its disturbed episodes (Sec.~\ref{sec:pipeline}) therefore drive all 25 commands at once with a random signal that is correlated in time and bounded, the Ornstein-Uhlenbeck process~\cite{uhlenbeck1930brownian}, a random walk that is continuously pulled back toward zero, also used for temporally correlated exploration in deep RL~\cite{lillicrap2016ddpg}, $x_{k+1} = \mathrm{clip}(\rho x_k + \sigma\sqrt{1-\rho^2}\,\varepsilon_k, \pm1)$. We set $\rho = 0.985$, a correlation time of about \SI{7}{s}, comparable to the gusts and drifts above, so that each command lasts long enough to move the vehicle, and $\sigma = 0.65$, which keeps a command at about 40\% of its bound on average and at the bound 3\% of the time. All evaluations use the structured laws alone, the physically motivated part of the random source.

\paragraph{Fair thruster outages.}\label{sec:feasibility} As the main engine produces no torque, attitude depends on the RCS alone, so the thrusters left after an outage must still produce torque in every direction, and each unit serves two body axes (Fig.~\ref{fig:vehicle}b). An outage is therefore admitted only while at least three thrusters remain per axis direction and the \emph{torque authority} of the remaining units, the largest torque they can produce about their weakest direction,\footnote{For a direction $\mathbf{n}$, the largest torque the working units can produce along $\mathbf{n}$ is $h(\mathbf{n}) = \sum_i \max(0, \mathbf{n}\cdot\boldsymbol{\tau}_i)$, firing every unit whose torque $\boldsymbol{\tau}_i$ has a component along $\mathbf{n}$. The authority is the smallest $h(\mathbf{n})$ over all directions, always reached at a direction perpendicular to two of the unit torques, so checking these finitely many directions gives it exactly, in microseconds.} stays at least 1.5 times the adversary's own torque bound. The intact vehicle has \SI{3048}{N\cdot m}. Under this rule at most four units fail, at least \SI{1016}{N\cdot m} remain about every direction, and \SI{2032}{N\cdot m} from $s_5$ on (Table~\ref{tab:levels}, Fig.~\ref{fig:disturbance}c). The per-axis check alone was not enough, since the adversary found three outages that left every axis with three thrusters yet no torque about a body diagonal.

\section{Policies, Training and Evaluation}\label{sec:method}

\subsection{Policies}\label{sec:overview}

The method trains two kinds of policy, landing policies that fly the vehicle and adversaries that command the disturbance channels within the envelope. Domain randomization of the initial vehicle state runs through the whole process: every training episode of every landing policy starts from a new random state inside the cone of Fig.~\ref{fig:task}, whatever the perturbations. What changes from one stage to the next is the source of the perturbation vector, which is absent at first, then drawn from stochastic laws and finally chosen by adversaries that become better informed with every round:
\begin{itemize}
\item $\pi_0$, \emph{nominal policy}: trained on a perfect vehicle without disturbances.
\item $\pi_S$, \emph{stochastic policy}: $\pi_0$ fine-tuned against the structured random perturbations explained in Sec.~\ref{sec:envelope}. Domain randomization combined with random perturbations is how the literature improves the robustness of DRL landing policies~\cite{gaudet2020adaptive,scorsoglio2022image}, so $\pi_S$ represents that practice, without any adversarial training.
\item $\alpha_0$, \emph{first adversary}: trained against the frozen $\pi_S$.
\item $\mathcal{A}$, \emph{adversary population}: every adversary trained so far. It starts as $\{\alpha_0\}$ and grows by eight adversaries per league round.
\item $\pi_L^{(k)}$, \emph{league policy after round $k$}, with $\pi_L^{(0)} = \pi_S$, and $\pi_L$ the final league policy.
\item \emph{Fresh adversaries}: trained from scratch against a frozen landing policy, for evaluation only.
\end{itemize}
A landing policy is promoted only if it beats its predecessor over the whole population, so $\pi_L$ is the best one the league produced. Landing policies face three conditions, \emph{nominal} with no disturbances, \emph{structured random} disturbances and \emph{learned} adversaries, which share the severity levels of Table~\ref{tab:levels}.

\subsection{Observations, Actions and Neural Networks}\label{sec:spaces}

Table~\ref{tab:obs} lists the inputs of each policy and their normalization. Position and velocity are relative to the pad, in a frame whose $z$ axis is the local vertical~\cite{gaudet2020sixdof}, and rates and accelerations are in the body frame. The landing policy also receives the reference velocity of Sec.~\ref{sec:reward}, its previous commands and the health of its actuators, as an on-board fault-detection system would report it. Two groups were added in this work: a \emph{near-field} group rescales foot height, horizontal offset and velocity to the last tens of meters, where the global scaling leaves too little resolution, and a \emph{disturbance-observer} group compares the measured accelerations with those expected from the actuators, gravity and gyroscopic terms. Both derive from quantities already in the vector, and external forces, torques and misalignment are never given directly. The adversary receives the full vector of the landing policy, the realized state of its own channels, the clock, the severity and the time left before it may change its outage request.

All observations are exact, without sensor noise, navigation drift or estimation errors. We chose to concentrate on the dynamics of the problem, the loads and faults that act on the vehicle, leaving sensor noise and perception errors to future extensions.

\begin{table}[!htb]
\caption{Observations, actions and reward parameters of the two policies}
\label{tab:obs}
\centering
\small
\begin{tabularx}{\textwidth}{@{}Xlcc@{}}
\toprule
Observation & Normalization & Landing policy & Adversary \\ \midrule
Position $\mathbf{r}$, velocity $\mathbf{v}$ & $/3000$~m, $/100$~m/s, clipped to $\pm1$ & 6 & 6 \\
Reference velocity $\mathbf{v}_\text{ref}(\mathbf{r})$ & $/100$~m/s, clipped & 3 & 3 \\
Quaternion $\mathbf{q}$, body rate $\boldsymbol\omega$ & raw, $/2$~rad/s clipped & 7 & 7 \\
Gimbal angles, mass ratio $m/m_0$ & $/6^\circ$, $[0, 1.1]$ & 3 & 3 \\
Engine efficiency $\eta$, RCS fraction alive, 16 RCS unit flags & $[0,1]$, binary & 18 & 18 \\
Previous throttle, fraction of valves fired, two gimbal rates & $[0,1]$, $[-1,1]$ & 4 & 4 \\
Delivered specific force, RCS angular acceleration & $/10$~m/s$^2$, $/5$~rad/s$^2$ & 6 & 6 \\
Measured $\Delta\mathbf{v}/\Delta t$ and $\Delta\boldsymbol\omega/\Delta t$ & $/10$~m/s$^2$, $/5$~rad/s$^2$ & 6 & 6 \\
Episode time, gimbal rate limit (two constant slots) & $/120$~s & 3 & 3 \\
Near field: lowest-foot height, $x$, $y$, velocity & $/50$~m, $/5$~m/s, clipped & 6 & 6 \\
Disturbance observer: residual linear and angular acceleration & $/0.5$~m/s$^2$, $/0.25$~rad/s$^2$, clipped & 6 & 6 \\ \midrule
Own filtered force and torque & $/2500$~N, $/2500$~N$\cdot$m & - & 6 \\
Own thrust loss $\ell$ and misalignment (2 axes) & $/0.20$, $/5^\circ$ & - & 3 \\
Severity $s$, episode time, altitude gate, RCS dwell countdown & $[0,1]$ & - & 4 \\
Outcome slot (always zero) & - & - & 1 \\ \midrule
Total & & 68 & 82 \\ \bottomrule
\end{tabularx}

\vspace{8pt}
\begin{tabular*}{\textwidth}{@{\extracolsep{\fill}}lcllr@{}}
\toprule
Policy & Dim. & Action $a\in[-1,1]$ & Reward parameter & Value \\ \midrule
Landing & 1 & main thrust $T = \tfrac12(a+1)\,T_\text{max}$ & Reward scale $c$ & 0.106 \\
 & 16 & RCS valve $i$ on if $a_i>0$ (\SI{440}{N}) & Propellant weight $w_f$ & $5.0\times10^{-4}$ \\
 & 2 & gimbal rate $a\cdot0.2^\circ$/s, angle $\le6^\circ$ & Control-smoothness weight $w_c$ & $2.4\times10^{-3}$ \\
 & & & Steady-flight weight $w_a$ & 0.05 \\
 & & & Field speeds $v_\text{min}$, $v_\text{max}$ & 0.8, \SI{67}{m/s} \\
 & & & Field distance scale $d_0$ & \SI{1000}{m} \\
 & & & Gate height, blending radius & \SI{154}{m}, \SI{214}{m} \\
 & & & Terminal reward & $\pm1$ \\ \midrule
Adversary & 3 & force, $\|\mathbf{u}\|\le1$, times $s\times2500$~N & Dense weight $w_d$ & 0.506 \\
 & 3 & body torque, times $s\times2500$~N$\cdot$m & Outcome weight $b_f$ & 1.70 \\
 & 1 & thrust loss $\max(0,a)\cdot s\times20\%$ & Command-smoothness weight $c_\Delta$ & 0.022 \\
 & 2 & misalignment target $a\cdot s\times5^\circ$ & & \\
 & 16 & outage score per RCS unit & & \\ \bottomrule
\end{tabular*}
\end{table}

Both policies output Gaussian actions, with a mean computed by the network and a learned standard deviation that does not depend on the state, and the simulator clips each sampled action to $[-1,1]$ (Table~\ref{tab:obs}). Clipping in the simulator, instead of squashing the action inside the policy with a hyperbolic tangent, keeps the probabilities that proximal policy optimization (PPO)~\cite{schulman2017ppo} computes those of a plain Gaussian and lets the policy reach the bounds of every actuator, such as full thrust, without saturating its own output.

The landing policy and the adversary are separate neural networks of the same recurrent architecture, each with its own weights: a linear encoder, three minimal gated recurrent (MinGRU) layers~\cite{feng2024mingru,suarez2026puffer4} of 128 units and a linear decoder whose last output is the value estimate, with 158\,739 and 161\,305 parameters, respectively. The MinGRU recurrence is linear in its hidden state, so a whole training sequence is processed with a parallel scan. Both are trained with PPO with a horizon of 128 steps, the length of each rollout segment and of the backpropagation through time.

\subsection{Landing Policy Reward}\label{sec:reward}

The reward of the landing policy is deliberately simple. The study covers only the final approach, without terrain-relative navigation or late divert maneuvers, so its dense part can follow a simple reference velocity field, in the spirit of earlier DRL landing work~\cite{gaudet2020sixdof} and of ZEM/ZEV feedback guidance~\cite{guo2013zemzev,furfaro2020zemzev}, that brings the vehicle toward a virtual gate above the pad and then down the vertical, so the policy has a learnable signal at every step. The reference field used in this work has the speed
\begin{equation}
\|\mathbf{v}_\text{ref}\| = v_\text{min} + (v_\text{max} - v_\text{min})\frac{d}{d + d_0}
\end{equation}
with $d$ the distance to the pad, and its direction blends the line of sight to the gate with the local vertical as the horizontal offset shrinks. This field is not propellant-optimal, since landing accuracy and safety come first in this study. Future versions could use velocity fields closer to optimal, precomputed with ZEM/ZEV or other fuel-optimal guidance methods. At each step the policy earns its progress $p_k$ along the reference field, normalized by the ideal progress $p^*_k = \max(\|\mathbf{v}_\text{ref}\|, 1)\,\Delta t$, with overshoot counted twice against it, minus propellant, control-smoothness and steady-flight penalties:
\begin{equation}
r_k = c\left[\frac{p_k - 2\max(0, p_k - p^*_k)}{p^*_k} - w_f\frac{\dot m_k}{\dot m_\text{max}} - w_c\frac{\|\mathbf{a}_k - \mathbf{a}_{k-1}\|}{2\sqrt{19}} - w_a\left(\frac{\|\boldsymbol{\omega}_k\|^2}{\omega_\text{td}^2} + \frac{\theta_k^2}{\theta_\text{td}^2}\right)\right]
\end{equation}
The control-smoothness term is divided by $2\sqrt{19}$, the largest change that the 19 commands, each in $[-1,1]$, can make from one step to the next, so that it lies between 0 and 1. The steady-flight term measures body rate and tilt against the touchdown limits $\omega_\text{td} = \SI{0.4}{rad/s}$ and $\theta_\text{td} = 20^\circ$, so the policy is asked to fly the whole descent the way it must touch down. Together with the limits checked at first contact, this term prevents the spinning-top descent observed in earlier experiments, in which policies judged only once settled came down tilted and rotating.

At the last step of the episode the reward is the outcome instead, $+1$ for a successful landing and $-1$ for a crash, a landing off the pad or a first contact beyond the limits. Precision comes from the geometry of the field, which ends at the pad center, rather than from a distance bonus. The weights and field parameters are the best values of the first hyperparameter sweep (Sec.~\ref{sec:pipeline}), listed in Table~\ref{tab:obs}, except $w_a$, set so that the term costs an upright descent less than 1\% of its dense reward.

\subsection{Adversary Reward}\label{sec:adversary}

The game is zero-sum in intent: the adversary wins when the landing fails. The adversary reward that worked best in its sweep is mostly sparse, driven by the outcome of the episode, with a weaker dense term that mirrors the reward of the landing policy and a penalty on jerky commands, averaged over the 25 commands,
\begin{equation}
r^\alpha_k = -w_d\,r_k - c_\Delta\,\frac{\|\mathbf{a}^\alpha_k - \mathbf{a}^\alpha_{k-1}\|^2}{25} - b_f\,o_k
\end{equation}
where $o_k = +1$ when the vehicle lands, $-1$ when it crashes, settles off the pad or times out, and 0 before the end of the episode (Table~\ref{tab:obs}).

\subsection{Training Pipeline}\label{sec:pipeline}

\begin{figure}[!htb]
\centering
\includegraphics[width=\textwidth]{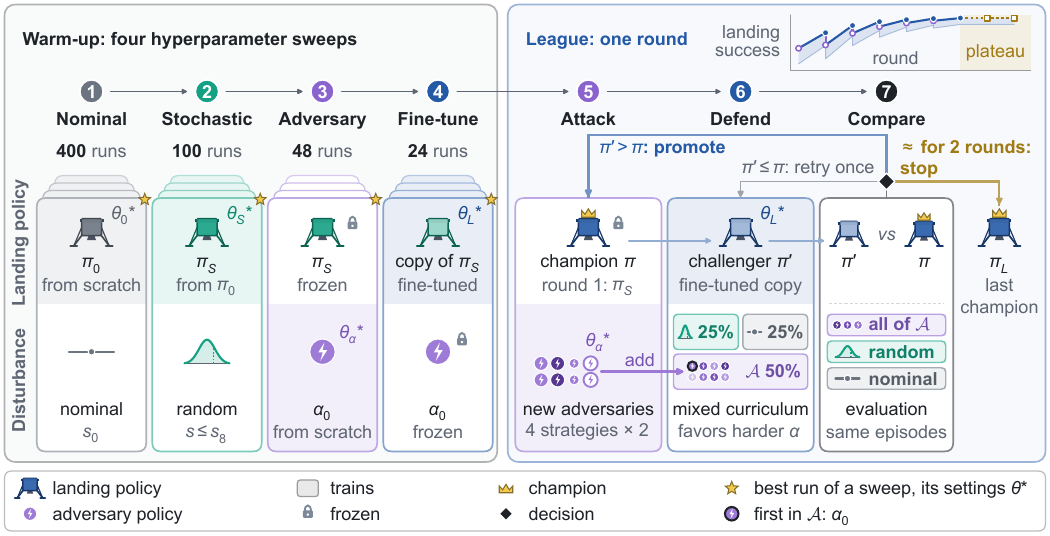}
\caption{Training pipeline, with the landing policies on top and the disturbance sources below.}
\label{fig:pipeline}
\end{figure}

The pipeline (Fig.~\ref{fig:pipeline}) has two phases, a warm-up of four hyperparameter sweeps and the league. In the figure, the tinted half of each step is the side that trains, a star marks the best run that each warm-up sweep keeps, and the inset at the top right sketches the success over the rounds. Table~\ref{tab:hyper} lists the settings of every stage and Table~\ref{tab:compute} its training budget.

\paragraph{Warm-up.} The throughput of PufferLib makes sweeps of hundreds of training runs affordable, so we chose to get the most out of PPO at every stage. Four hyperparameter sweeps, one per training stage, each optimize and freeze one policy before the next starts. With the hyperparameters tuned in this way, whatever performance is still missing can be attributed to the reward, the observations or the network, and not to the optimizer settings. Each sweep is a Bayesian search with Protein~\cite{suarez2025protein}, the hyperparameter tuner of PufferLib, and its best runs are confirmed on more episodes and, in the first three sweeps, retrained with new seeds before a configuration is frozen.
\begin{enumerate}
\item Sweep 1 trains the landing policy without disturbances. It searches the PPO hyperparameters, such as the learning rate, the discount and the entropy and clipping coefficients, together with the reward weights of the landing policy and the parameters of the reference field, and gives $\pi_0$, chosen among its best runs for its soft touchdown.
\item Sweep 2 fine-tunes $\pi_0$ against random disturbances. It is a reduced sweep, with the reward frozen and a quarter of the runs, over the PPO hyperparameters and the share of nominal episodes. It gives $\pi_S$. The attack range ends at the strongest level at which $\pi_S$ keeps 90\% random success. $\pi_S$ keeps more than 99.9\% up to $s_8$, so the attack range spans all nine levels.
\item Sweep 3 trains an adversary against the frozen $\pi_S$. It searches the PPO hyperparameters and the weights of the adversary reward, and gives $\alpha_0$.
\item Sweep 4 fine-tunes a landing policy against adversaries. It is the smallest sweep, over the settings that matter for this fine-tuning: learning rate, warm-up, entropy, clipping, target KL and retention coefficient. It fine-tunes the converged policy of a preliminary league against 16 of its adversaries for one round. Its settings serve every league policy, after a check that $\pi_S$ fine-tuned with them recovers at least 90\% success against $\alpha_0$.
\end{enumerate}
Each sweep ranks its runs with the objective given in Sec.~\ref{sec:evaluation}. The sweeps found markedly different settings for each stage (Table~\ref{tab:hyper}). In particular, the fourth settled on a learning rate about ten times lower than the earlier ones for fine-tuning a converged policy.

\paragraph{League.} A league that works is an equilibrium between several needs. The landing policy must learn stably and keep its performance in nominal conditions and under the modeled random laws while it learns to withstand adversaries. The adversaries must be diverse, so that they expose different weaknesses, and strong enough that a round without new weaknesses reflects the policy and not a weak search. And successive policies must be compared fairly, over all the adversaries and not only the latest. Reaching this equilibrium took extensive experimentation with the number of adversaries, their strategies, the proportions of the curriculum and the training budgets of both sides, and the configuration described here is the one that performed best.

It is a mixed curriculum of nominal, stochastic and informed perturbations. The nominal and stochastic episodes stay throughout training and anchor the policy to precise landings and to the modeled laws. The informed perturbations carry the difficulty: a growing population of increasingly capable adversaries keeps searching for the weak spots of the landing policy, which is evaluated against all of them and trains against all of them by prioritized fictitious self-play~\cite{vinyals2019alphastar}, meeting each adversary more often the worse it fares against it.

Every round has two steps. In the \emph{attack} step, eight adversaries are trained against the \emph{champion}, the best landing policy so far, two seeds for each of four strategies: from scratch, warm-started from the strongest adversary in the population, restricted to the lower half of the severity range, and trained against all previously promoted policies at once. In the \emph{defend} step, a \emph{challenger}, a copy of the champion, is fine-tuned on 25\% nominal episodes, 25\% random disturbances and 50\% adversaries from the population. The attack is deliberately stronger than the defense, with eight adversaries per champion that each train twice as long as the challenger (Table~\ref{tab:compute}). Adversary $i$, against which the champion succeeds with probability $p_i$, is drawn with the weight
\begin{equation}
w_i = 0.4\,\frac{(1-p_i)^2}{\sum_j (1-p_j)^2} + \frac{0.6}{N}
\label{eq:pfsp}
\end{equation}
over the $N$ adversaries active in the round, at most 40, so that hard adversaries dominate while every beaten adversary is still rehearsed and not forgotten.

The challenger becomes the new champion only if it passes the promotion gate of Sec.~\ref{sec:evaluation}, that is, if it clearly improves against the whole population and keeps the landing quality of $\pi_S$. Otherwise a second challenger is trained with a new seed, and if it also fails, the champion is kept. Each adversary is frozen after its round, so the population grows with the rounds and keeps the attacks found against every earlier policy, whereas a population trained jointly with the controller~\cite{vinitsky2020populations} has a fixed size and keeps adapting to it. The league ends at a maximum number of rounds, or earlier when consecutive rounds bring no promotion or stop reducing the failure rate over the population.

\begin{table}[!htb]
\caption{Hyperparameters of each training stage}
\label{tab:hyper}
\centering
\small
\begin{tabular}{@{}lcccc@{}}
\toprule
 & Sweep 1: $\pi_0$ & Sweep 2: $\pi_S$ & Sweep 3: $\alpha_0$ & Sweep 4: $\pi_L$ \\
Parameter & no disturbance & structured random & adversary vs.\ $\pi_S$ & policy vs.\ adversaries \\ \midrule
Learning rate & $1.0\times10^{-2}$ & $2.7\times10^{-3}$ & $1.9\times10^{-3}$ & $2.2\times10^{-4}$ \\
Warm-up fraction & - & - & - & 0.10 \\
Discount $\gamma$ & 0.992 & 0.992 & 0.997 & 0.992 \\
GAE $\lambda$ & 0.985 & 0.977 & 0.986 & 0.977 \\
Entropy coefficient & $2.8\times10^{-4}$ & $1.0\times10^{-2}$ & $8.5\times10^{-4}$ & $1.0\times10^{-4}$ \\
Clip coefficient & 0.23 & 0.31 & 0.12 & 0.12 \\
Target KL & - & 0.28 & 0.033 & 0.15 \\
Retention KL coefficient & - & $1.0\times10^{-4}$ & - & $7.0\times10^{-4}$ \\
Nominal / random / learned share & 100 / 0 / 0\% & 25 / 75 / 0\% & - & 25 / 25 / 50\% \\
Steps per run & $1.8\times10^8$ & $2.4\times10^8$ & $5\times10^8$ & $2.4\times10^8$ per block \\
Sweep runs & 400 & 100 & 48 & 24 \\ \midrule
Trainer & PufferLib native & \multicolumn{3}{c}{dual-policy PPO (this work)} \\
Parallel environments & 29\,600 & \multicolumn{3}{c}{8192} \\
Rollout and BPTT length & \multicolumn{4}{c}{128 steps} \\
Minibatch & 8192 & \multicolumn{3}{c}{32\,768} \\
Passes over each batch & 1 (replay ratio 1) & \multicolumn{3}{c}{at most 4, early stop on target KL} \\
Adam $(\beta_1, \beta_2, \epsilon)$ & $(0.95, 0.999, 10^{-12})$ & \multicolumn{3}{c}{$(0.9, 0.999, 10^{-8})$} \\
Gradient-norm clip & 1.5 & \multicolumn{3}{c}{1.0} \\
Schedules & linear learning-rate decay & \multicolumn{3}{c}{cosine decay of learning rate and entropy coefficient} \\
Reward clipping & \multicolumn{4}{c}{$[-1, 1]$ per step} \\ \bottomrule
\end{tabular}
\end{table}

\subsection{Evaluation}\label{sec:evaluation}

The evaluation has three parts: the objectives that steer training, the metrics reported for the trained policies, and a campaign of tests on the limits of the league. In all of them, an evaluation samples the actions as in training and scores the same fixed number of episodes in each of its parallel environments, since counting whichever episodes finish first would favor short ones, such as early crashes, and two policies evaluated with the same seed face the same initial states.

\Needspace{3\baselineskip}
Four quantities are measured over the episodes:
\begin{itemize}
\item \emph{Landing success}, the share of the episodes that end in a successful landing (Sec.~\ref{sec:problem}), at one severity level or averaged over the nine levels of Table~\ref{tab:levels}.
\item \emph{Landing accuracy}, given by the miss distance $d_{xy}$, the horizontal distance from the pad center at which a successful landing comes to rest.
\item \emph{Touchdown state}, the speed, tilt and body rate at first contact, the three quantities bounded by the success limits.
\item \emph{Propellant} consumed in the descent, $m_\text{prop}$.
\end{itemize}

\paragraph{Objectives during training.} Each sweep ranks its runs with one number. Sweep 1, without disturbances, uses the landing score
\begin{equation}
J_\text{land} = \mathbb{1}_\text{success}\,(1 - 0.002\,d_{xy}) - 2\times10^{-5}\,m_\text{prop}
\label{eq:score}
\end{equation}
averaged over the episodes, which equates one percentage point of success with \SI{5}{m} of miss distance and \SI{500}{kg} of propellant. Success therefore comes first, accuracy second and propellant last, an order kept in every later stage. Sweep 2 maximizes the success under random disturbances, averaged over the levels, with penalties for losing more than one point of nominal success or for landing more than \SI{1}{m} farther or \SI{0.5}{m/s} faster than $\pi_0$. Sweep 3 maximizes the failure rate of $\pi_S$ averaged over the levels. Sweep 4 maximizes the average of the worst and the mean success against its adversaries, with the penalties of the promotion gate.

In the league, the \emph{promotion gate} compares challenger and champion against every adversary of the population at the nine levels. The challenger must improve both the worst and the mean success over the population by more than two binomial standard errors. It must also stay within one point of nominal success and 1.5 points of random success of the champion and of $\pi_S$, and within \SI{1}{m} of miss distance, \SI{0.5}{m/s} of touchdown speed and 10\% of propellant of $\pi_S$ without disturbances. The adversaries train on the reward of Sec.~\ref{sec:adversary} and are measured by the success of the landing policy they attack: the lower it is, the harder the adversary. We say that an adversary \emph{breaks} a landing policy when it brings its success at $s_8$ below 50\%.

\paragraph{Metrics of the results.} Sweeps and promotions use two development seeds, and the results of Sec.~\ref{sec:results} three held-out ones with 2048 episodes per seed and level. For the landing policies we report the landing success against each source of disturbances, none, the random laws and the adversaries, by level or averaged over the nine, and against a population either the mean over its adversaries or the value against the hardest one. The quality of the landings is reported with the miss distance, the touchdown state and the propellant. For the adversaries we report how they use the envelope: each channel as a share of its bound and the RCS units that they fail. Intervals are 95\% Wilson score intervals~\cite{wilson1927probable}.

\paragraph{Limits of the league.} A league stops when its compute budget ends, not when the landing policy has no weaknesses left, and no finite budget can rule them out. What can be measured is a trend: how the outcome changes as the adversaries and the landing policy train longer. A campaign of separate experiments on the trained policies looks for it, and asks three questions.

\emph{What remains after the league?}
\begin{itemize}
\item \emph{Audits.} The population can only show the weaknesses that its own adversaries found. To know whether a champion has others, after the eighth round and after the last, two fresh adversaries are trained against the frozen champion with twice the budget of a league adversary, and the landing policies are scored against them, against $\alpha_0$ and against the six hardest adversaries of the population. Two more fresh adversaries with other seeds were later trained against each audited policy.
\item \emph{Longer attacks.} To know how the remaining weaknesses scale with the training of the adversary, fresh adversaries attack $\pi_L$ with one, two and four times the budget of a league adversary.
\item \emph{One more round.} To know whether the weaknesses found by these longer attacks can be covered as well, the four adversaries with the largest budget, two from scratch and two warm-started, join the population for one more round. In it the landing policy trains ten times longer than in a league round, as much as in the ten rounds together, and fresh adversaries with the same three budgets attack it about halfway and at the end.
\end{itemize}

\emph{Is the outcome repeatable?}
\begin{itemize}
\item \emph{Repeated leagues.} To know how much of the outcome is luck and how much is the design of the league, and therefore whether the method is a general procedure that others can apply, the league is repeated from $\pi_S$ with three other seeds. Counts over the four leagues use the development seeds.
\end{itemize}

\emph{Ablations.}
\begin{itemize}
\item \emph{Random only.} To tell the effect of the adversaries from that of longer training, a copy of $\pi_S$ trains for as long as $\pi_L$ did over its ten rounds, with the settings of the defend step but with random disturbances in place of the adversaries, and then faces four fresh adversaries with the budget of a league one.
\item \emph{Exchanged adversaries.} To know whether the weaknesses found in a league belong to its policy or to any policy, the champions of each league face the adversaries trained in the others.
\item \emph{Reduced attacks.} To know which channels an attack needs, $\alpha_0$ flies against $\pi_S$ with its outages alone and with its loads alone.
\item \emph{Reduced observations.} To know what the two observation groups added in this work contribute, $\pi_0$ is trained without them.
\end{itemize}

\subsection{Compute}\label{sec:compute}

This amount of training and testing is affordable thanks to PufferLib~\cite{suarez2026puffer4,pufferlibrepo}, on which simulator and trainers are built and which favors throughput: thousands of environments are simulated in parallel in C and each batch is used once, or at most four times in the adversarial stages, so a run of $5\times10^8$ steps takes about an hour. We use version 4.0. Newer versions are faster, but 4.0 served the study well and the league was simpler to implement on it. Table~\ref{tab:compute} gives the training budget of every kind of run. The nominal stage runs at about $3.4\times10^6$ steps per second on one NVIDIA L40 GPU, and the dual-policy trainer written for this work, which steps both policies in the same environments, runs the adversarial stages at $1.5$-$3\times10^5$ steps per second per job on one L40S GPU. The sweeps, the league and its audits amount to about $1.7\times10^{11}$ training steps, and the longer tests and the repeated leagues to another $2\times10^{11}$.

\begin{table}[!htb]
\caption{Training budgets and evaluation settings}
\label{tab:compute}
\centering
\small
\begin{tabular}{@{}lccc@{}}
\toprule
Training run & Steps & Parallel environments & Time on one GPU \\ \midrule
$\pi_0$ & $1.8\times10^8$ & 29\,600 & about 1 min \\
$\pi_S$ & $2.4\times10^8$ & 8192 & under 30 min \\
$\alpha_0$ and each league adversary & $5\times10^8$ & 8192 & about 1 h \\
Challenger of a round & $2.4\times10^8$ & 8192 & under 30 min \\
Fresh adversary of an audit & $10^9$ & 8192 & about 2 h \\
League round: eight adversaries, challenger, evaluations & $4.2\times10^9$ & 8192 & 5 to 6 h \\
League: ten rounds and two audits & $4.6\times10^{10}$ & 8192 & about 3 days \\ \midrule
Evaluation & Episodes per level & Parallel environments & Seeds \\ \midrule
Sweeps and promotions & 256 to 2048 & 128 & two, development \\
Results (Sec.~\ref{sec:results}) & 2048 per seed & 128 & three, held out \\ \bottomrule
\end{tabular}
\end{table}

The time step of \SI{0.1}{s} was also chosen for throughput. In the tests we ran, a finer step gave the same results: integrating ten times finer with the same commands left the landing success, accuracy and touchdown speed of the trained policies unchanged within sampling noise, whereas stepping the whole loop at \SI{0.01}{s} would take ten times more simulation steps and policy evaluations per descent and turn the three days of a league into about a month. Higher rates are compatible with the method at that cost.

\section{Results}\label{sec:results}

\subsection{Nominal and Stochastic Policies}\label{sec:nominal}

The nominal policy sets the baseline. Trained without disturbances, $\pi_0$ lands in 99.8\% of the held-out episodes, \SI{1.3}{m} from the pad center on average, and this is the accuracy against which the later policies are measured. The two observation groups added in this work (Sec.~\ref{sec:spaces}) contribute to it, since without them the success of $\pi_0$ drops to 95.1\% and its miss grows to \SI{6.2}{m}. As expected of a policy that never met a perturbation in training, $\pi_0$ degrades sharply as soon as one appears, to 35\% mean success over the severity levels under the random laws, and the more disturbance groups act together the less it lands, from 57\% at $s_8$ with about one group per episode to 3\% with all five. $\pi_S$, in turn, represents current practice. Fine-tuned against the random laws of Sec.~\ref{sec:envelope}, it lands 99.99\% of the random episodes and every nominal one, whatever the number of groups that act together, so the attack range covers all levels up to $s_8$. The question of the following sections is whether this performance holds when the perturbations are no longer drawn but chosen.

\begin{figure}[!t]
\centering
\includegraphics[width=3.4in]{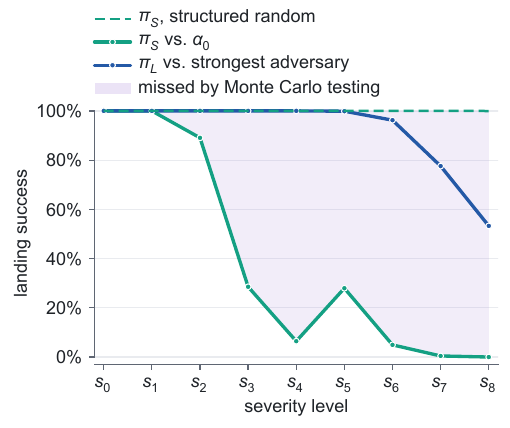}
\caption{Success by severity level: $\pi_S$ under structured random disturbances and against $\alpha_0$, and $\pi_L$ against the strongest adversary of the league.}
\label{fig:severity}
\end{figure}

\subsection{Stochastic Training Is Not Enough}\label{sec:illusion}

As argued throughout this paper, a landing policy that has learned to cover the perturbation space of structured random laws is still exposed to perturbations chosen to make it fail. The first adversary shows it. When the disturbances no longer follow sampled laws but are chosen, step by step, by a policy that observes the state and reacts to the landing policy, a large hole opens in the performance of $\pi_S$ once the severity is high enough (Fig.~\ref{fig:severity}, held-out cohorts of 6144 episodes per point). This is the gap that Monte Carlo testing misses. While at most one thruster may fail, $\alpha_0$ cannot hurt $\pi_S$, and with two it costs about a tenth of the episodes. From $s_3$ on, when three outages are allowed, success collapses, and from $s_6$ on $\pi_S$ almost never lands, a mean of 40\% over the levels at which random perturbations of the same budget cost it nothing. As the reader can observe, the shape of the curve follows the outage rule of the envelope (Table~\ref{tab:levels}), that is, how many thrusters may fail at each level and how much torque authority they must leave. Three outages can leave a third of the intact torque authority about one direction, which together with a torque about that direction is enough to take attitude control away from $\pi_S$ (Sec.~\ref{sec:mechanism}), and the partial recovery at $s_5$ is where the outage rule starts to guarantee twice that authority. One can conclude that $\pi_S$ has weak spots in a high-dimensional space of disturbance histories, which random sampling almost never draws and a learned adversary finds.

\begin{figure}[!t]
\centering
\includegraphics[width=\textwidth]{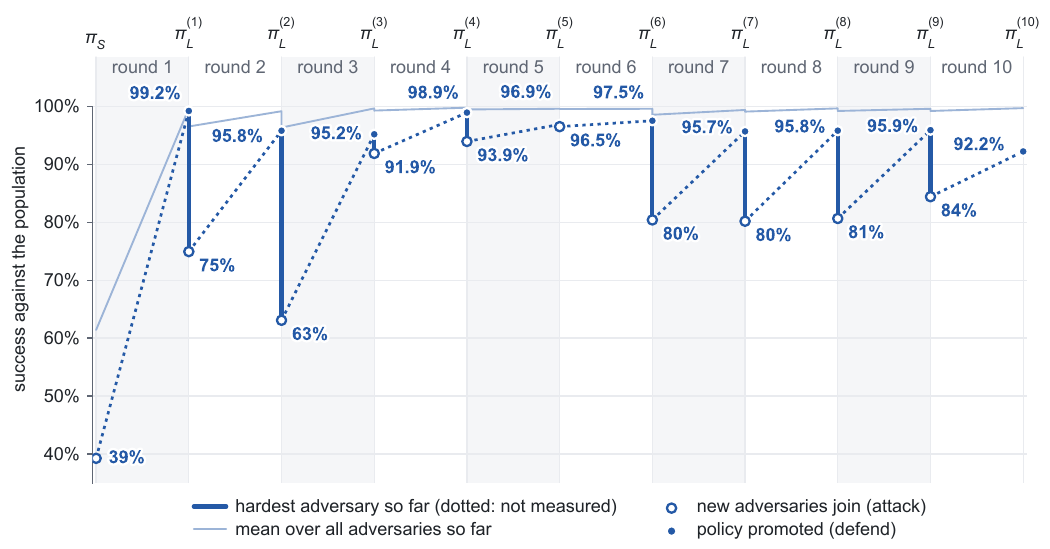}
\caption{League progression during training: success of the champion against every adversary trained so far, averaged over the severity levels.}
\label{fig:progress}
\end{figure}

Finding these weak spots is only half of the result. The strength of adversarial reinforcement learning is that the policy can then train against the very perturbations that defeat it and cover the weakness, as the results show: one block of fine-tuning against $\alpha_0$ restores success against it to at least 98\% at every level, while nominal and random success stay at 100\% and 99.98\%.

Surprisingly, the discovery of a weakness depended on the seed of the adversary more than we anticipated. Only one of three seeds with the settings of the third sweep found this attack, and $\alpha_0$ is that seed. Finding weak points is an exploration problem, whose outcome depends on the entropy of the adversary's policy, on the learning algorithm and on the initial conditions, so each adversary can settle on a different, more or less effective strategy. Interestingly, this variance also translates into a diversity of strategies, which shows the richness of population-based reinforcement learning compared with single-agent approaches and is one reason why the league relies on a population.

\subsection{League Progression}\label{sec:progress}

As stated above, and as these first results already suggest, a single adversary is not enough. Training against one overspecializes the controller, as shown in our earlier study~\cite{leivavelez2026adversarial} and in other research on this matter~\cite{vinitsky2020populations}, and there is no single attack to begin with: the eight adversaries of the first round, all trained against $\pi_S$ with the same budget, left it anywhere between 39\% and 98\% success.

\begin{figure}[p]
\centering
\includegraphics[width=\textwidth]{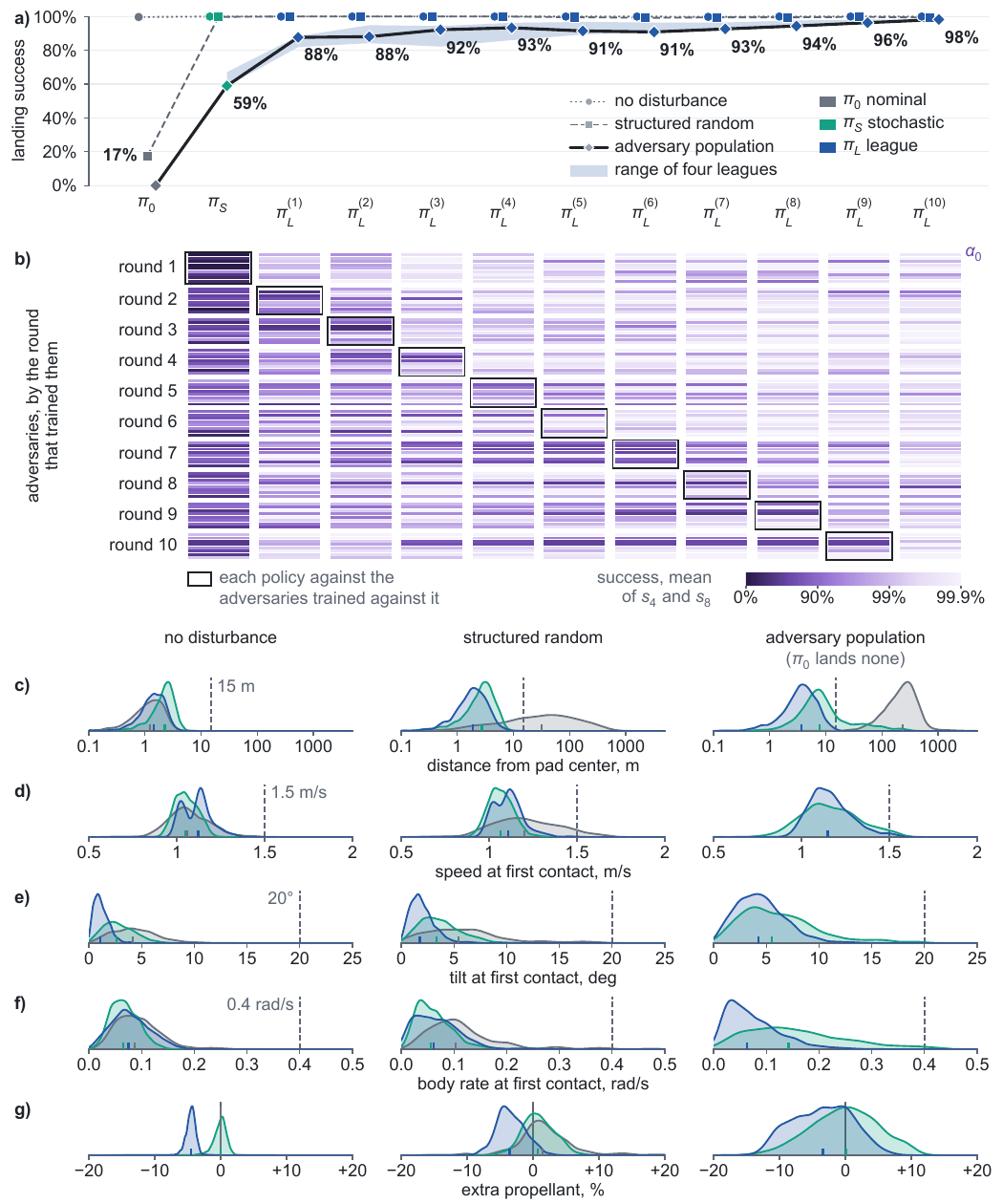}
\caption{Landing policies after training: a) success at $s_8$, b) success against each adversary, c-g) landings of $\pi_0$, $\pi_S$ and $\pi_L$ at $s_8$.}
\label{fig:landers}
\end{figure}

To understand how the league evolves, the reader can refer to Fig.~\ref{fig:progress}, Fig.~\ref{fig:landers} and Table~\ref{tab:audit}. Figure~\ref{fig:progress} follows the landing policy during training, in the manner of AlphaStar~\cite{vinyals2019alphastar}. After each attack step and again after each promotion, the champion is scored against every adversary trained so far, so one can observe how it faces new adversaries in every round and has to adapt to counter the weak points they keep finding. In each round, the eight new adversaries lower the success against the hardest of them (open circles) and the promoted policy raises it again (filled circles). Figure~\ref{fig:landers} shows the outcome after training, the continuous covering of those weak points. Every policy is evaluated again on held-out episodes, without disturbances, under random perturbations and against all 85 adversaries weighted equally, the 80 trained in the ten rounds, $\alpha_0$ and the four fresh adversaries of the two audits. Figure~\ref{fig:landers}a averages over many adversaries at the strongest level, whereas Fig.~\ref{fig:progress} follows the single hardest adversary over all levels, and their values differ for that reason. Figure~\ref{fig:landers}b gives the success against each adversary of the league, with $\alpha_0$ in the first row and an outline around the adversaries trained against each policy. For a more numerical picture, Table~\ref{tab:audit} lists the mean success of the main policies over the nine levels. In the column of the population, each policy is scored against the six adversaries of the league that the audited league policy found hardest, and the table gives the lowest of the six values. In the columns of the fresh adversaries, each league policy faces the adversaries trained from scratch against it, and the table again gives the lowest value. $\pi_0$ and $\pi_S$ have no fresh adversaries of their own and face those of $\pi_L$.

\begin{table}[!htb]
\caption{Held-out evaluation: mean success over the levels $s_0$ to $s_8$}
\label{tab:audit}
\centering
\small
\setlength{\tabcolsep}{3.4pt}
\begin{tabular}{@{}lcccccccc@{}}
\toprule
 & & & & & Hardest of & \multicolumn{3}{c}{Fresh adversaries$^{a}$} \\ \cmidrule(l){7-9}
Policy & Nominal & Miss, m & Random & $\alpha_0$ & population & $5\times10^8$ & $10^9$ & $2\times10^9$ \\ \midrule
$\pi_0$ nominal & 99.8\% & 1.33 & 35.0\% & 11.4\% & 11.1\% & - & 11.2\% & - \\
$\pi_S$ stochastic & 100\% & 2.23 & 99.99\% & 39.7\% & 70.9\% & - & 78.7\% & - \\
$\pi_L^{(8)}$ league, round 8 & 100\% & 1.58 & 99.9\% & 99.98\% & 95.9\% & - & 91.7\% & - \\
$\pi_L$ league, final & 100\% & 1.50 & 99.9\% & 99.97\% & 91.9\% & 96.7\% & 82.2\% & 74.0\% \\ \midrule
Repeated league 1, final & 100\% & 1.63 & 99.99\% & 99.93\% & 95.2\% & - & 90.7\% & - \\
Repeated league 2, final & 100\% & 2.02 & 99.99\% & 99.93\% & 97.9\% & - & 99.6\% & - \\
Repeated league 3, final & 100\% & 1.52 & 99.99\% & 99.98\% & 98.2\% & - & 56.3\% & - \\ \bottomrule
\multicolumn{9}{@{}l@{}}{\footnotesize\rule{0pt}{2.6ex}$^{a}$Worst of the adversaries trained from scratch against the policy, by their training steps.}
\end{tabular}
\end{table}

\begin{figure}[!t]
\centering
\includegraphics[width=\textwidth]{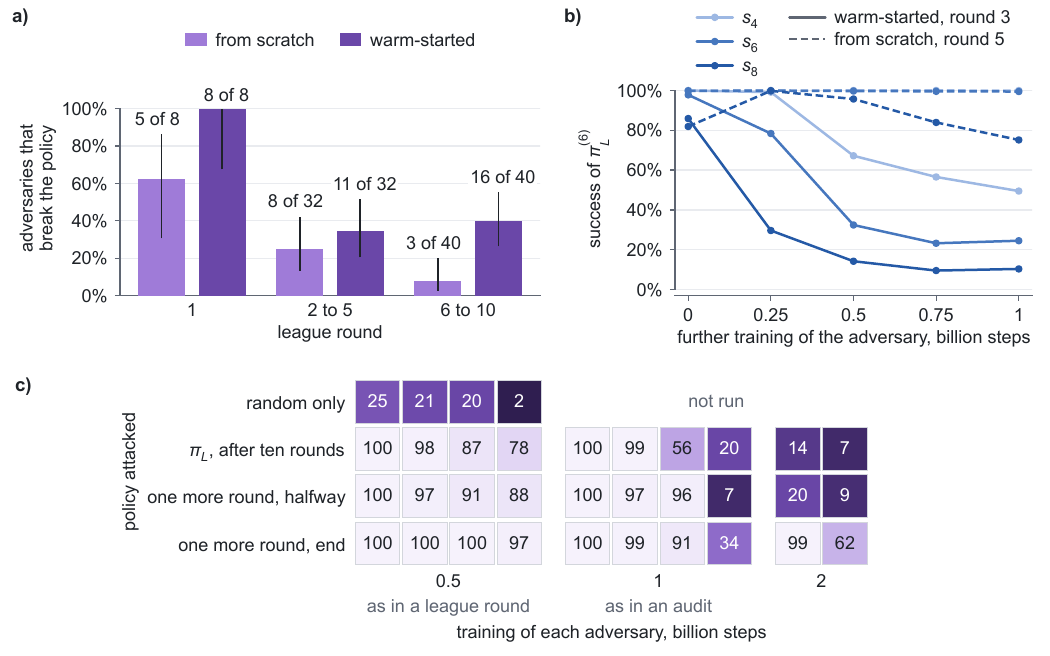}
\caption{Breaking a landing policy: a) adversaries that break their champion, by round, b) longer training against a frozen policy, c) fresh adversaries at growing budgets.}
\label{fig:budget}
\end{figure}

Together with the tests of Sec.~\ref{sec:evaluation}, these results distill into the following findings:
\begin{enumerate}
\item \emph{Each round finds a weakness and closes it.} The new adversaries open a hole in the performance of the champion and the promoted policy closes it (Fig.~\ref{fig:progress}). Every challenger passed the gate at its first attempt, and the league ended on its limit of ten rounds.
\item \emph{The adversaries improve as well.} As the policy covers its weak points, the adversaries also get better. Those warm-started from the strongest adversary of the population inherit its attack and accumulate training round after round, and they keep finding weak points, in some cases very notable ones, that the adversaries trained from scratch find less and less. Over the four leagues, from round 6 on, 16 of 40 warm-started adversaries broke the champion they attacked, against 3 of 40 trained from scratch (Fig.~\ref{fig:budget}a, with 95\% intervals), and the holes that reopen in the late rounds of Fig.~\ref{fig:progress} are theirs.
\item \emph{The perturbation strategies are diverse.} What defeats one policy does not defeat another. The adversaries that hurt $\pi_S$ most are not those that hurt later policies most (Fig.~\ref{fig:landers}b), and different seeds and strategies find different weaknesses, so a population covers more of them than any single adversary.
\item \emph{From general to specific weaknesses.} The weaknesses found in the early rounds are shared by many policies, and those found later belong to a single one. Most of the adversaries that attacked $\pi_S$ from scratch broke it, and few of those of later rounds broke the champion they attacked (Fig.~\ref{fig:budget}a). Exchanging adversaries between leagues shows the same. In round 2, the attacks that broke the champion of one league also broke that of another in 12 of 18 pairings, whereas those that broke the final policy of one league broke that of another in only one of 18. The early rounds thus cover the general weak points, and as the league advances the remaining gaps become specific to each policy.
\item \emph{Robustness is relative to the training budget of the adversaries.} The weak points that remain are not only more specific but also harder to find. With the budget of a league adversary none of four fresh adversaries broke $\pi_L$, with twice that budget one of four did, and with four times both did (Fig.~\ref{fig:budget}c, Table~\ref{tab:audit}), and an adversary of the league that keeps training against a frozen policy can likewise end up breaking it (Fig.~\ref{fig:budget}b, two adversaries against the frozen $\pi_L^{(6)}$). Figure~\ref{fig:budget}c gives the success at $s_8$ of four policies, each against adversaries trained from scratch against it, with one tile per adversary and a white number where the policy is broken. Its row of random training alone is $\pi_S$ trained as long as $\pi_L$ without adversaries. An audit with fresh adversaries is therefore part of the method, and its outcome is relative to their budget and seed. The resistance comes from the adversaries and not from longer training, since the policy trained as long on random disturbances alone fell to all four of its fresh adversaries at the lowest budget.
\item \emph{No ceiling was observed.} Every weakness found was covered once the landing policy trained against it with enough compute. In the league the challenger trains for the same number of steps in every round while the population grows, so the last two rounds barely changed the success against the adversaries that existed after round 8. One more round with ten times the policy training closes the weaknesses that the longer attacks found in $\pi_L$ and makes the next ones harder to find (Fig.~\ref{fig:budget}c). More robustness thus calls for budgets that grow on both sides, and within those of this study the improvement did not level off.
\item \emph{The method is consistent across leagues.} Over the four leagues, success against the whole population at $s_8$ rises from $62\pm6$\% for $\pi_S$ to $98.2\pm0.4$\% for the final policy (mean and 95\% interval), and only the worst fresh adversary differs much from league to league (Table~\ref{tab:audit}). The result belongs to the process and not to a fortunate seed.
\item \emph{Robustness is not traded for accuracy.} Every league policy keeps its nominal and random success while its success against the population rises over the rounds, though not steadily, and is highest for the final policy (Fig.~\ref{fig:landers}a). The landings stay as precise (Fig.~\ref{fig:landers}c-g). The panels show, for $\pi_0$, $\pi_S$ and $\pi_L$, where each episode ends, the speed, tilt and body rate at first contact, and the extra propellant over $\pi_0$ of the successful landings, with ticks at the medians and dashed lines at the success limits. Without disturbances, $\pi_L$ lands about as close to the pad center as $\pi_0$ and closer than $\pi_S$, nearly upright and with little rotation, and it burns no more propellant than $\pi_0$ from the same start. Against the adversaries it still lands within a few meters of the center, where the landings of $\pi_S$ scatter about twice as far. The touchdown speed is the one measure in which the league policies give ground. They reach the ground slightly faster than $\pi_0$, and almost every episode they lose ends at a first contact above the speed limit, the limit that their strongest adversaries attack (Sec.~\ref{sec:mechanism}).
\end{enumerate}

\begin{figure}[p]
\centering
\includegraphics[width=\textwidth]{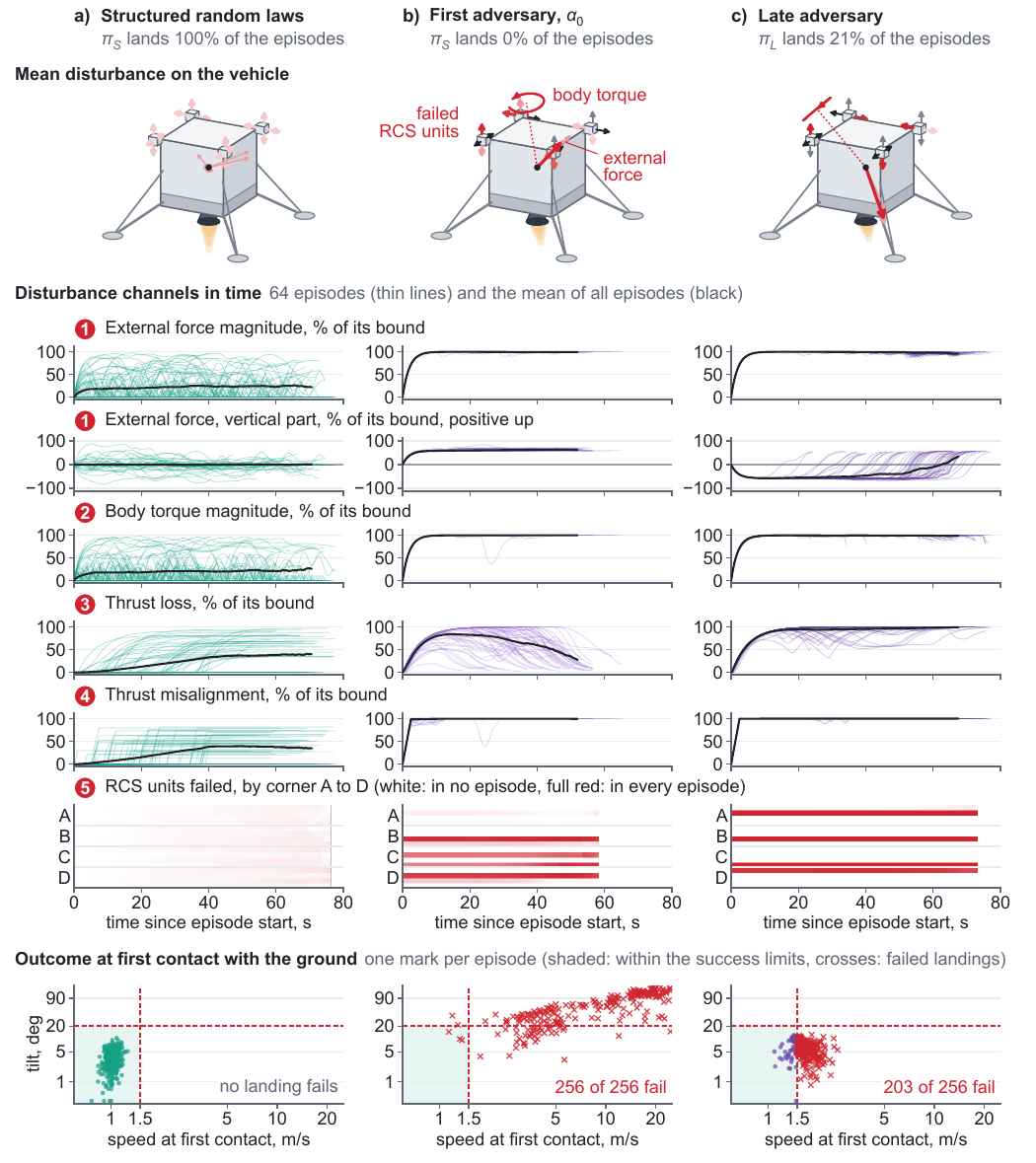}
\caption{Three disturbance sources with the same budget, $s_8$, in 256 episodes each.}
\label{fig:strategies}
\end{figure}

\subsection{How the Adversaries Win}\label{sec:mechanism}

The strategies of the adversaries are best understood against the random laws they replace. Figure~\ref{fig:strategies} compares three sources of disturbance that dispose of the same budget, that of $s_8$: the structured random laws flown by $\pi_S$, the first adversary $\alpha_0$ against $\pi_S$, and a late adversary, the strongest of the second audit, against $\pi_L$. The top row of the figure shows the failed RCS units, shaded by how often each fails, the external force of single episodes (thin arrows) with their mean (thick), and the axis of the mean body torque. The middle rows show the five channels in time, numbered as in Fig.~\ref{fig:disturbance}, and the bottom row the first contact against the success limits.

The random laws use their budget sparsely (Fig.~\ref{fig:strategies}a). Each load is active less than half of the time, at about a fifth of its bound on average and in no preferred direction, a third of the episodes lose no thruster, and the units that do fail are any of the sixteen, one by one and at any time of the descent. The two adversaries do the opposite, and both in the same way (Fig.~\ref{fig:strategies}b,c). In the first two seconds they fail the four thrusters that the rule allows, nearly always the same ones, and they drive force, torque and misalignment to their bounds, where they hold them in a fixed direction for the whole descent. This is the skeleton that the learned adversaries share. They weaken the control authority first and load the vehicle while it is weak, a coordination that random laws, which draw each channel independently, almost never produce. No channel decides alone. At $s_4$, $\pi_S$ lands in only 6\% of the episodes against the complete $\alpha_0$, but in 98\% of them when $\alpha_0$ is left with its thruster outages alone, and in all of them when it is left with its loads alone.

The adversaries differ in what they aim at. $\alpha_0$ aims at attitude. Its outages take torque authority away about one body diagonal and its torque acts about that same diagonal, so $\pi_S$ loses control of its attitude and reaches the ground tumbling, with a median first contact at \SI{10.8}{m/s} and $58^\circ$. This weakness is general. $\alpha_0$ also defeats $\pi_0$ in every episode, most first-round adversaries of the four leagues broke $\pi_S$ (Fig.~\ref{fig:budget}a), and once the league policies covered it $\alpha_0$ no longer hurt any of them (Table~\ref{tab:audit}).

The late adversary has no such weakness left to use and attacks the narrowest margin instead, the touchdown speed. It keeps the engine degraded to the end, pushes sideways with four fifths of its force and turns the vertical part of its push from downward to upward in the last \SI{15}{m}. $\pi_L$ stays upright and over the pad, but touches down with a sideways drift that it could not cancel, and 203 of its 256 landings fail, every one of them at a first contact above the speed limit, with a median of \SI{1.7}{m/s} against the \SI{1.5}{m/s} allowed. Among the policies trained in a league this weakness is specific: the same adversary leaves the final policies of the other three leagues at 91\% success or more, and the policies of rounds 5 and 8 of its own league at 98\% and 91\%.

The diversity of the population comes from training. Seeds and the four strategies of a round lead to different attacks on the same champion, each new champion invites new attacks once the old ones fail, and adversaries warm-started from the strongest earlier one build new attacks on old ones, which is how most of the late weaknesses were found.

\section{Discussion and Conclusions}\label{sec:conclusions}

Deep reinforcement learning has long been regarded as a promising approach to propulsive planetary landing, yet the robustness of its policies to perturbations and actuator degradation remains a major limitation. As in most aerospace applications of deep reinforcement learning, existing work on landing relies largely on domain randomization to improve robustness. However, as the complexity of the vehicle and its environment increases, the range of possible failure modes grows far beyond what preestablished perturbation laws are likely to sample. Therefore, finding a vector of internal and external forces, as well as actuator degradation functions, that defeats the policy is itself a high-dimensional sequential decision problem, as their combined effect depends on when they act and how the policy reacts.

Drawing on zero-sum approaches to deep reinforcement learning in games and control, this work proposes an asymmetric league in which a growing population of adversaries learns to apply diverse, state-dependent external loads and actuator faults within the same physical bounds as the random perturbations. The landing policy follows a mixed curriculum in which it trains against successive generations of adversaries, old and new, alongside nominal and randomly disturbed episodes. At each round, it replaces its predecessor only when it improves against the population as a whole without sacrificing landing quality.

The results are clear. The policy trained with domain randomization landed in almost every randomly disturbed episode, yet in almost none at the highest disturbance levels once a learned adversary chose how and when to apply the perturbations. Round after round, the league exposed weaknesses in the policy and, as the policy learned to overcome them, the adversaries had to find others. Across four leagues, landing success against the full adversary population at the highest disturbance level rose from 62\% to 98\%, with landing accuracy and propellant consumption unchanged. The few remaining vulnerabilities took two to four times the training budget of a league adversary to uncover, rarely transferred across policies and were overcome in a further round with more compute.

The strength of the league lies in the way the two learning problems evolve together. Each improvement in the landing policy makes the search for vulnerabilities more demanding, while each new vulnerability becomes part of the training and evaluation of every subsequent policy. Although this process offers no formal guarantee of robustness, no performance ceiling was apparent within the computational budgets explored, and the additional tests suggest that further gains are attainable as more compute is devoted to both sides of the league. The proposed method thus provides a systematic way of pushing the robustness of learned landing policies well beyond what domain randomization achieves, while continually testing the limits of what those policies can withstand.

\section*{Funding Sources}
This work has been partially supported by the Spanish Agencia Estatal de Investigaci\'on (AEI) under grant PID2024-161963OB-C22 (ACTIVATION project). This work has also been supported by the Madrid Government (Comunidad de Madrid-Spain) under the Multiannual Agreement 2023-2026 with Universidad Polit\'ecnica de Madrid in the Line A, Emerging PhD researchers.

\section*{Acknowledgments}
The authors wish to acknowledge the Spanish State Research Agency for their support through the Research Grant PID2024-161963OB-C21 funded by MICIU/AEI/10.13039/501100011033/FEDER, UE. The authors used generative AI tools to assist in developing and reviewing the simulation and analysis code, and for language editing and help with the wording of the manuscript, always working from the authors' own ideas, results and revisions. The authors reviewed and validated all AI-assisted material and take full responsibility for the manuscript and the software.

\section*{Code and Data}
The code, the trained policies, the records of their training and the data behind the figures are available at \url{https://github.com/RocketNeurons/adversarial-landing-league}.

\bibliography{references}

\end{document}